\documentclass[11pt,a4paper]{article}
\usepackage[textwidth=6.50in,top=0.90in,bottom=0.88in,headheight=14pt,headsep=13pt,footskip=28pt]{geometry}
\usepackage[T1]{fontenc}
\usepackage{lmodern,microtype,amsmath,amssymb,graphicx,booktabs,array,xcolor}
\usepackage[font=small,labelfont=bf,hypcap=false,labelsep=period,skip=5pt]{caption}
\usepackage{fancyhdr}
\usepackage[numbers,sort&compress]{natbib}
\usepackage{hyperref}
\ifdefined\pdfinfoomitdate\pdfinfoomitdate=1\fi
\ifdefined\pdftrailerid\pdftrailerid{}\fi
\ifdefined\pdfsuppressptexinfo\pdfsuppressptexinfo=15\fi
\definecolor{navy}{HTML}{003049}
\definecolor{muted}{HTML}{52616A}
\hypersetup{colorlinks=true,allcolors=navy,
 pdftitle={FLARE: Flight Length and Reward Estimation from LLM Preferences in Drone Swarms},
 pdfauthor={Hadi Fares and Ammar Mohanna}}
\newcommand{\panel}[4]{\par\medskip\begin{minipage}{\linewidth}\centering
  \includegraphics[width=#2\linewidth]{figs/#1}\captionof{figure}{#3}\label{fig:#4}\end{minipage}\par\smallskip}
\newcommand{\tabstart}[2]{\par\smallskip\begin{minipage}{\linewidth}\centering\small\captionof{table}{#1}\label{tab:#2}}
\newcommand{\tabend}{\end{minipage}\par\smallskip}
\newcommand{\key}[1]{\textbf{\color{navy}#1}\enspace}
\newcommand{\clip}{\operatorname{clip}}

\begin{document}
\thispagestyle{plain}
\begin{center}
{\color{navy}\rule{\linewidth}{1.15pt}}\\[10pt]
{\LARGE\bfseries {\color{navy}FLARE:} Flight Length and Reward Estimation\\[3pt]
from LLM Preferences in Drone Swarms\par}
\vspace{13pt}
\begin{tabular}{@{}c@{\qquad\qquad}c@{}}
\textbf{Hadi Fares} & \textbf{Ammar Mohanna}\\
\small\href{mailto:hnf01@mail.aub.edu}{\texttt{hnf01@mail.aub.edu}} &
\small\href{mailto:am288@aub.edu.lb}{\texttt{am288@aub.edu.lb}}
\end{tabular}\\[4pt]
American University of Beirut\\[3pt]
{\small Code, models and data \enspace\url{https://github.com/mrfares11/FLARE}}\\[4pt]
{\color{navy}\rule{\linewidth}{0.45pt}}
\end{center}

\begin{center}\textbf{Abstract}\end{center}
\vspace{-5pt}
\begingroup\small\leftskip=1.2em\rightskip=1.2em
We study preference learning for teams of seven simulated drones. Under neutral instructions, a language model chose the longer flight in 55.9\% of 143 comparisons with step counts hidden and 93.7\% on the same pairs with counts shown. We trained policies on separate judgments that prioritized survival. Averaging step scores left their offset undetermined. Shifting that offset changed survival without changing predicted preferences. We compared learned and constant rewards restricted to the same region near demonstrations. On Formation, the constant earned higher return under a tight restriction (1,021 versus 792). With a wider restriction, both returns fell and the ranking reversed (329 versus 540). On Escort, the learned reward reduced drift at the wider setting, but all 20 gated policies had higher tracking error than a stationary reference over a fixed window.
\par\endgroup

\section{Introduction}
Preference learning converts comparisons of behavior into step rewards~\cite{christiano2017deep,wang2024rlvlmf,klissarov2024motif}. In a drone swarm, one failure ends the episode for every agent. A reward that favors longer flights can therefore increase team return even if the drones lose their formation.

Adding a constant to each step reward can leave trajectory rankings unchanged while altering the incentive to survive~\cite{skalse2023invariance,knox2024models,kostrikov2019dac}. Proximity to demonstrations already provides an imitation signal~\cite{reddy2020sqil,wang2019red}. We test how the judge responds to visible duration and how much the learned score adds once both policies use the same proximity rule.

\section{Experimental setting}\label{sec:setup}
Seven quadrotors share a reward in OmniDrones~\cite{xu2023omnidrones}. A flight lasts up to 600 steps of 16\,ms. It ends early if any drone falls below 0.20\,m, any pair comes within 0.23\,m, or a vehicle state becomes nonfinite. We evaluate each policy by the sum of the engineered rewards over agents and time, regardless of its training reward. Returns are comparable within each task.

\panel{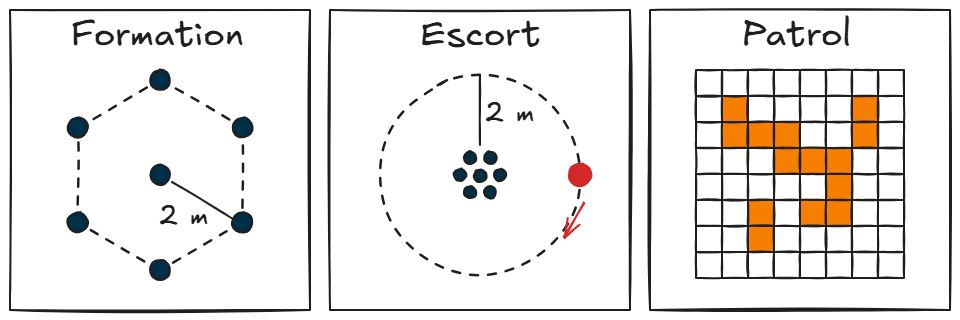}{.63}{Formation requires a regular hexagon of radius 2\,m around a central drone at a fixed target. Escort moves the target along a circle of radius 2\,m. Patrol rewards visits to new cells on an $8\times8$ grid.}{tasks}
\clearpage
\section{Duration and judge preferences}\label{sec:display}
For each task we recorded 16 flights at each of four checkpoints of one policy trained on the engineered reward. We sampled 150 pairs from these 64 flights, targeting 70\% across checkpoints, and randomized their left and right positions. The judge saw top-down paths without policy identities or task returns.

\key{Paired display test}One model (recorded as Claude Fable 5) judged the same Formation pairs under two rubrics. The neutral prompt described the task and causes of early termination. The survival-first prompt also prioritized survival over late-flight shape. Each rubric had two versions, with step counts hidden or shown. We varied the panel titles and the corresponding prompt sentence together. Paths and side assignments stayed fixed. Each judgment used a fresh session.

\panel{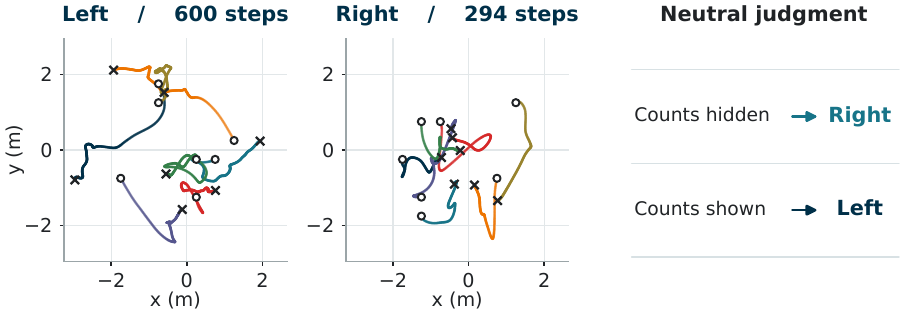}{.88}{One neutral comparison, redrawn on common axes. Circles mark starts and crosses mark last positions. The shorter flight had slightly lower mean shape error over the shared interval (1.49 versus 1.52\,m).}{example}

\key{Shape and duration}Shape error is the Hausdorff distance between the centered swarm and the template. We averaged it over the shorter flight's usable duration, treating differences below 0.02\,m as ties. In 63 pairs, the shorter flight maintained better shape. Even with counts hidden, the paths could convey duration.

\panel{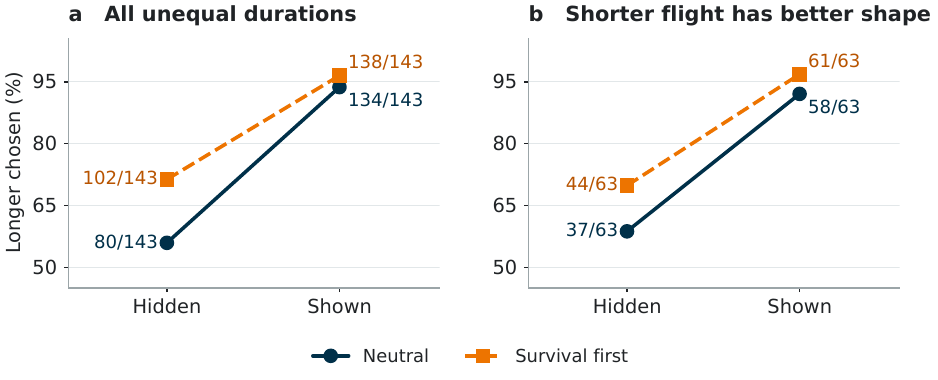}{.86}{Fraction choosing the longer flight across all unequal durations (a) and when survival conflicts with shape (b). Seven pairs had equal duration. The one tie with counts hidden under survival-first instructions stays in both denominators.}{duration}

\key{Paired changes}Under neutral instructions, 54 decisions switched to the longer flight and none switched away, a 37.8 percentage point increase. With survival prioritized the increase was 25.2 points. Since pairs share flights, we omitted each flight and its pairs in turn. The increases ranged from 35.0 to 39.4 and 22.8 to 26.3 points, respectively.

\clearpage
\section{Reward learning from flight pairs}\label{sec:method}
\key{Training labels}Policy training used separate judgments with visible durations and survival prioritized on Formation and Escort. Of 145 decisive Formation pairs, 140 had unequal durations. The interactive judge preferred the longer flight in 135. Its exact prompt and decoding settings are unavailable. The scripted Escort judge chose the longer flight in 139 of 150 pairs. Patrol used a spread-based rubric revised after inspecting task returns.

The original Formation displays and fits included the reset pose. The controlled displays, gate calibration and Escort data excluded it.

\panel{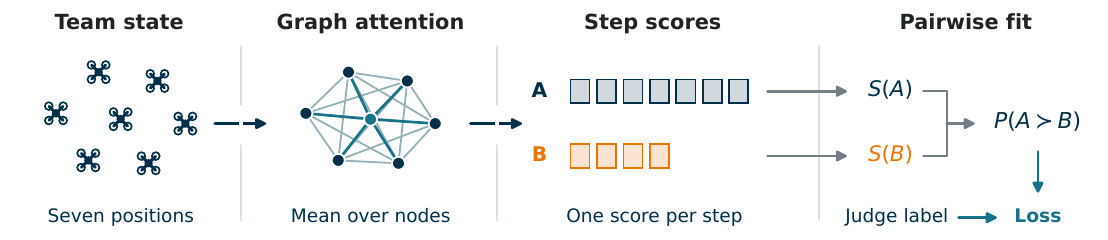}{.99}{Reward model. The same graph network scores each state of both flights. Each square represents one step. The judge supplies the training label for the pair.}{network}

\key{Trajectory scores}Multi-agent preference models can represent temporal and cooperative dependencies~\cite{zhu2024mapt,bui2025omapl}. We use graph attention~\cite{velickovic2018graph} to map drone and target positions to a shared score $r_\theta(s)$. For a flight $X$ of length $T_X$, the Bradley--Terry model~\cite{bradley1952rank} uses
\begin{equation}
 S(X)=\sum_{t=0}^{T_X-1}a_{Xt}r_\theta(s_{Xt}),\qquad
 P(A\succ B)=\sigma\big(S(A)-S(B)\big),
\end{equation}
where $\sigma$ is the logistic function. Adding $c$ to every step score changes the comparison margin by
\begin{equation}\label{eq:shift}
 \Delta(S(A)-S(B))=
 \begin{cases}
 0 & \text{mean},\quad a_{Xt}=1/T_X,\\
 c(T_A-T_B) & \text{sum},\quad a_{Xt}=1,\\
 c(\gamma^{T_B}-\gamma^{T_A})/(1-\gamma) & \text{discounted sum},\quad a_{Xt}=\gamma^t .
 \end{cases}
\end{equation}

\key{Survival incentive}A mean leaves $c$ unidentified. For either sum a positive offset favors length. If the longer flight always wins, increasing $c$ strictly improves the likelihood for fixed relative scores. For a policy with discount $\beta$, the same shift adds $c(1-\beta^T)/(1-\beta)$ to the return through failure at $T$. An extra step contributes $\beta^T c$ from the offset alone.

\panel{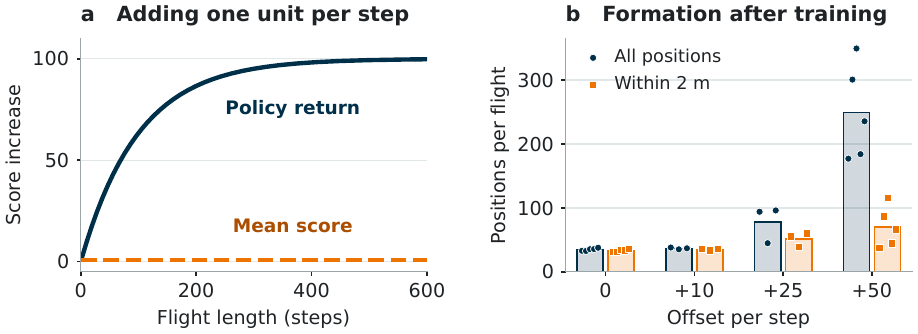}{.90}{Panel a isolates the offset contribution ($\beta=0.99$). In b, bars show mean counts per flight after shifting a mean fit. Orange counts only positions with shape error below 2\,m. Dots show individual policies.}{offset}

\clearpage
\section{Matching rewards near demonstrations}\label{sec:gate}
For drone positions $p_i$, centroid $\bar p$ and target $g$, we sample 20,000 descriptors from the demonstrations to form a bank $B$. Each drone finds its nearest match in $B$. The largest of the seven distances sets the team weight,
\begin{equation}\label{eq:gate}
 u_i=(p_i-\bar p,\,\bar p-g),\quad
 d(s)=\max_i\min_{b\in B}\|u_i-b\|_2,\quad
 w_\tau(s)=\clip(2-d(s)/\tau,0,1).
\end{equation}

\panel{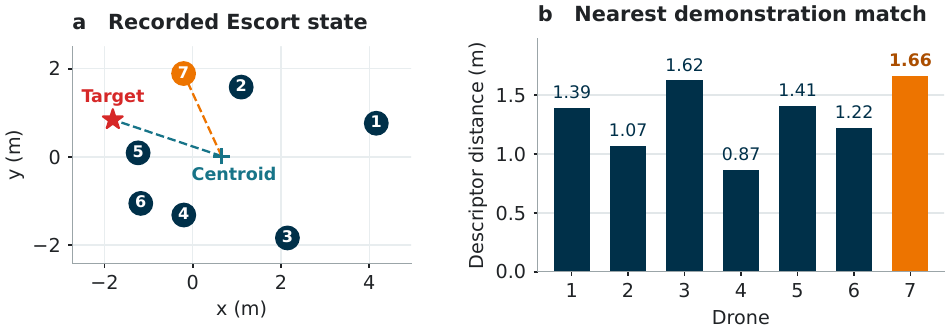}{.91}{Dashed segments show drone 7's two displacements in the horizontal plane. In six dimensions drone 7 has the poorest match, although drone 1 is farther from the centroid. The example uses the same exclusion rule as calibration.}{matches}

\key{Gate calibration}We exclude each flight from its own candidate matches and set $\tau$ at the 95th percentile of state distances. This gives 1.105\,m for Formation and 2.903\,m for Escort. Weight falls linearly from one at $\tau$ to zero at $2\tau$.

\panel{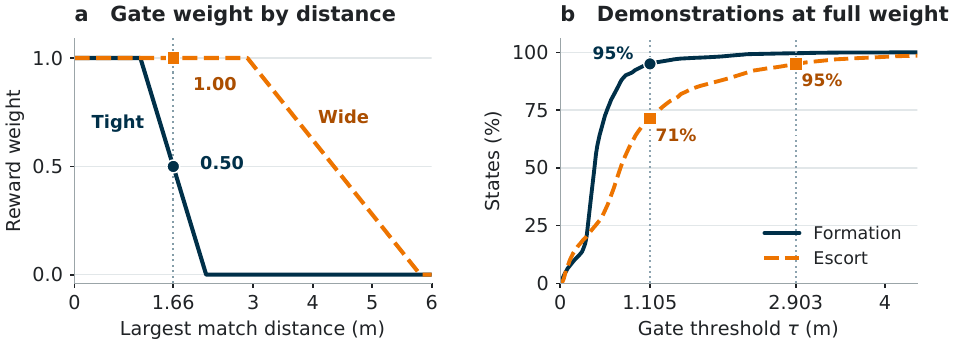}{.91}{The Escort state in Figure~\ref{fig:matches} receives half weight at the tight width and full weight at the wide width. At 1.105\,m, 95\% of Formation states and 71\% of Escort states receive full weight during calibration.}{coverage}

\key{Matched control}We clip discounted-sum scores ($\gamma=0.99$) at the first and 99th demonstration percentiles. We compare the clipped score $q(s)$ with its demonstration mean $\bar q$ under the same gate,
\begin{equation}\label{eq:rewards}
 r_{\rm learned}(s)=w_\tau(s)q(s),\qquad r_{\rm constant}(s)=w_\tau(s)\bar q .
\end{equation}
Each seed uses a fixed fit, bank and clipping limits across widths. The two policies can visit different states and receive different average rewards.

\key{Training and evaluation}We hold out 20\% of decisive pairs, minimize cross-entropy on the rest and freeze the reward. The bank uses all demonstration flights. We train matched policies with multi-agent PPO (MAPPO)~\cite{yu2022surprising}. We average 480 flights per policy and report means and sample SDs across five seeds~\cite{agarwal2021deep}. The two intermediate offsets in Figure~\ref{fig:offset} use three seeds each.

\clearpage
\section{Formation results}\label{sec:formation}
\subsection{Reward level, survival and shape}
All five mean fits gave the untrained policy negative average scores. Adding 50 to each score left the fitted preferences unchanged but increased mean flight time from 36 to 250 steps. Shape error remained high among survivors.

\panel{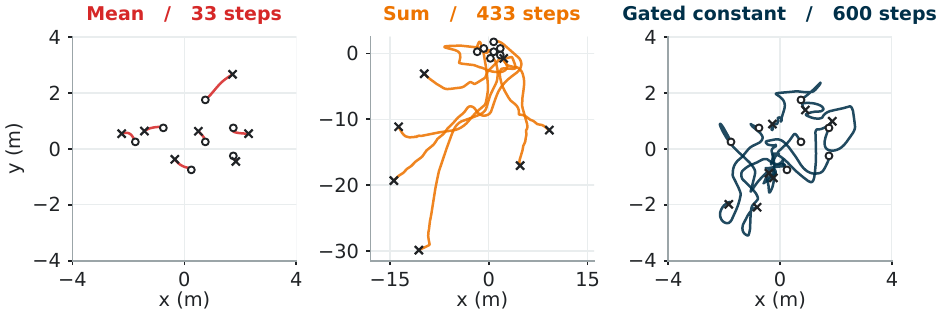}{.82}{Matched flights with different axis scales. Circles mark starts and crosses mark last positions.}{flights}

\tabstart{Ungated Formation policies. Window gives the percentage with at least 110 usable positions. Error is mean shape error over positions 101--110 for those flights. $Q_2$ counts positions with error below 2\,m per flight, including early failures. Failure counts are per 480 flights.}{formation}
\begin{tabular*}{\linewidth}{@{\extracolsep{\fill}}lrrrrrr@{}}
\toprule
Training reward & Steps & Return & Window (\%) & Error (m) & $Q_2$ & Failures\\
\midrule
Untrained & $71\pm6$ & $124.9\pm0.5$ & 23.1 & 12.09 & 35 & 480 \\
Engineered & $327\pm21$ & $1259\pm107$ & 75.8 & 1.56 & 306 & 349 \\
Mean & $36\pm2$ & $105\pm6$ & 0.0 & -- & 33 & 480 \\
Mean $+50$ & $250\pm75$ & $192\pm59$ & 69.8 & 6.34 & 70 & 431 \\
Unit reward & $160\pm42$ & $102\pm3$ & 35.8 & 13.55 & 33 & 440 \\
Sum & $241\pm65$ & $310\pm230$ & 67.4 & 5.82 & 133 & 427 \\
Discounted sum & $237\pm96$ & $176\pm115$ & 63.6 & 8.18 & 68 & 409 \\
 
\bottomrule
\end{tabular*}
\tabend

A unit reward more than quadrupled flight time relative to the mean fit, yet both policies averaged just 33 steps within tolerance. The sum and discounted sum prolonged flight with substantial drift. Restricting the discounted reward to states near demonstrations reduced error from 8.18 to 1.56\,m at $\tau=1.105$\,m.

\panel{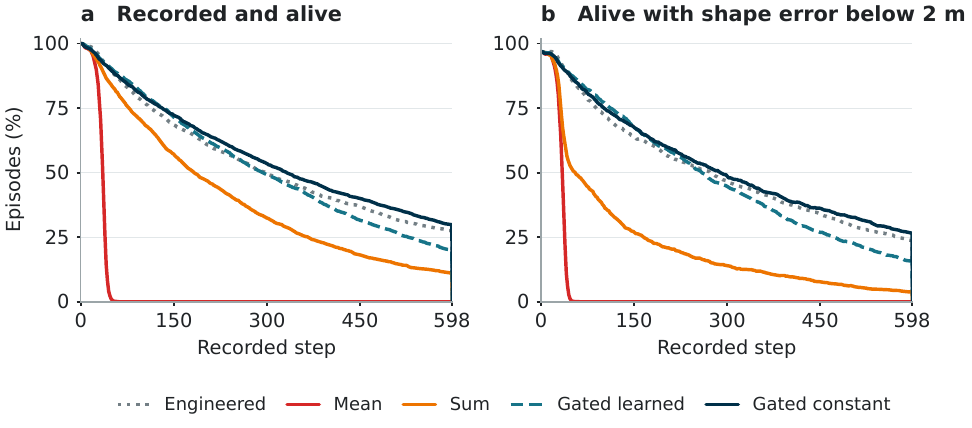}{.76}{Survival and shape over all flights. Gated rewards use $\tau=1.105$\,m.}{survival}

The tight constant yielded 319 steps within tolerance, versus 292 for the learned score. It led at all five cutoffs from 1.5 to 2.5\,m. These cutoffs admit large deviations. \textbf{No evaluated Formation policy met the strict criterion} of smoothed error below 0.30\,m for 25 consecutive steps.

\clearpage
\subsection{Effect of gate width on task return}\label{sec:width}
The constant led in all five seeds at 1.105\,m and the learned score led in all five at 1.500\,m. Widening the gate from 1.105 to 2.500\,m cost the constant 692 return points and the learned score 252. The tight constant had the highest return across the four widths.

\panel{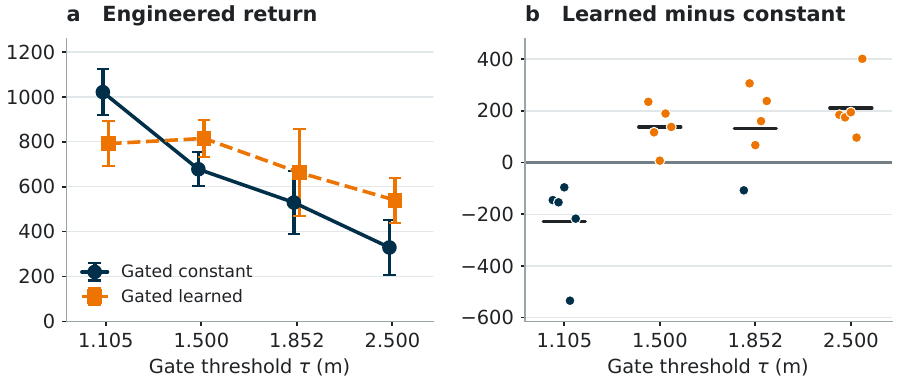}{.87}{Formation return at four tested widths. Panel a shows means and sample SDs. In panel b, each dot is the return difference for one matched seed. Horizontal bars mark means.}{width}

\tabstart{Constant (C) and learned (L) scores. Differences use unrounded returns. Wins count seeds favoring L. Error uses the same window as Table~\ref{tab:formation}. Counts are per 480 flights.}{widths}
\setlength{\tabcolsep}{3.4pt}
\begin{tabular*}{\linewidth}{@{\extracolsep{\fill}}lrrrrrrrrrr@{}}
\toprule
&\multicolumn{2}{c}{Return}&\multicolumn{2}{c}{Paired return}&\multicolumn{2}{c}{Error}&\multicolumn{2}{c}{Sep.\ flags}&\multicolumn{2}{c}{Failures}\\
\cmidrule(lr){2-3}\cmidrule(lr){4-5}\cmidrule(lr){6-7}\cmidrule(lr){8-9}\cmidrule(l){10-11}
$\tau$ (m) & C & L & $\text{L}-\text{C}\pm\text{SD}$ & Wins & C & L & C & L & C & L\\
\midrule
1.105 & 1021 & 792 & $-229\pm176$ & 0/5 & 1.55 & 1.56 & 286 & 312 & 337 & 383 \\
1.500 & 678 & 815 & $137\pm86$ & 5/5 & 1.79 & 1.64 & 224 & 274 & 347 & 349 \\
1.852 & 530 & 662 & $133\pm161$ & 4/5 & 2.25 & 1.91 & 199 & 236 & 338 & 324 \\
2.500 & 329 & 540 & $210\pm114$ & 5/5 & 3.29 & 2.16 & 136 & 208 & 349 & 304 \\
 
\bottomrule
\end{tabular*}
\tabend

\key{Sensitivity to scale}At 1.852\,m, rescaling the constant by factors of 1.001 and 1.08 yielded returns of 431 and 443, compared with 530 at the original scale. Variation across fits and training limits how precisely we can locate the reversal.

\key{Failure patterns}At 2.500\,m the learned score reduced failures by 45 per 480 flights but added 72 separation flags. We flag failed flights with minimum separation below 0.43\,m at the last recorded pose. This pose can precede failure by one step, leaving the cause uncertain.

\panel{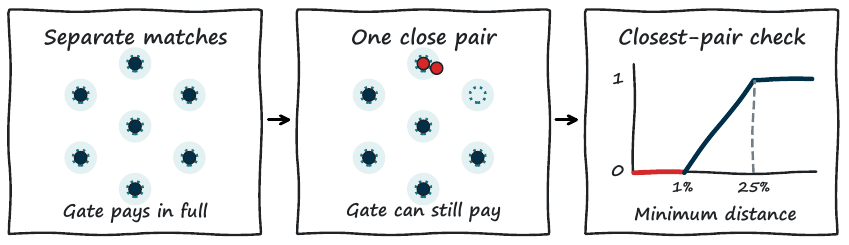}{.74}{Two drones can match one descriptor. The additional check scales the weight from zero to one between the first and 25th percentiles of minimum separation in demonstrations.}{joint}

\key{Joint configurations}We moved the closest pair to 0.10\,m separation in otherwise valid, fully weighted Formation states and recomputed the centroid. The gate still assigned full weight to 17,103 of 17,107 states. Adding the closest-pair check in Figure~\ref{fig:joint} to the tight learned reward reduced separation flags from 312 to 254 but increased altitude flags from 71 to 103.

\clearpage
\section{Escort results}\label{sec:escort}
The target advanced once per step independently of other environments. Each fit supplied both score types at the Formation and Escort reference widths.

\tabstart{Escort. MSE is mean squared centroid-to-target distance ($\mathrm{m}^2$) for flights reaching the window in Table~\ref{tab:formation}. Near steps average all flights. Separation flags and failures are per 480 flights.}{escort}
\setlength{\tabcolsep}{3pt}
\begin{tabular*}{\linewidth}{@{\extracolsep{\fill}}llrrrrrrrr@{}}
\toprule
& & & & & & \multicolumn{2}{c}{Near steps}& &\\
\cmidrule(lr){7-8}
$\tau$ (m) & Score & Steps & Return & Window (\%) & MSE & 2\,m & 2.5\,m & Sep. & Failures\\
\midrule
1.105 & Constant & $288\pm20$ & $412\pm25$ & 79.2 & 4.52 & 112 & 204 & 319 & 424 \\
 & Learned & $276\pm27$ & $403\pm40$ & 80.9 & 4.49 & 111 & 194 & 328 & 437 \\
2.903 & Constant & $254\pm52$ & $136\pm26$ & 61.2 & 14.82 & 20 & 47 & 96 & 364 \\
 & Learned & $344\pm25$ & $352\pm29$ & 74.8 & 6.55 & 98 & 154 & 200 & 315 \\
 
\bottomrule
\end{tabular*}
\tabend

\panel{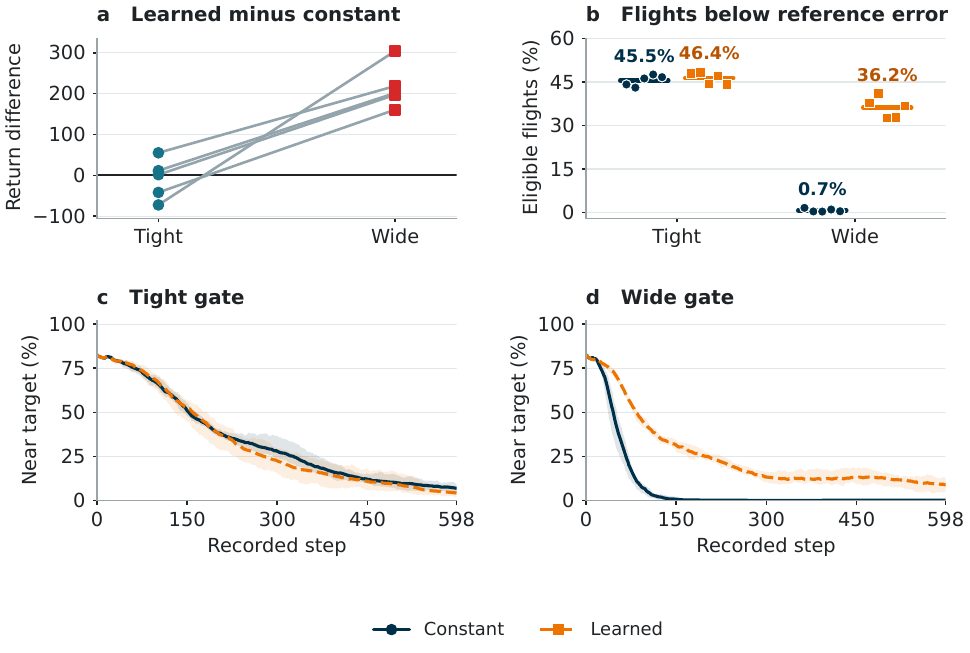}{.99}{Each line in panel a connects one seed across gate widths. In b, each point gives one policy?s fraction of eligible flights with MSE below $4\,\mathrm{m}^2$. Horizontal bars show means. Panels c and d include all flights and count those still recorded within 2.5\,m of the target. Shading spans the five policies.}{escort}

\key{Paired returns}The learned score led in three seeds at the tight width (mean difference $-9\pm49$) and all five at the wide width ($216\pm53$). The tight constant earned the highest mean return. Training on the engineered reward yielded $302\pm47$.

\key{Tracking}A stationary point at the circle center has squared error $4\,\mathrm{m}^2$. The lowest policy mean was $4.38\,\mathrm{m}^2$. At the wide gate, more flights with the learned score beat the stationary reference. Only flights reaching the window enter this comparison. Across all 480 flights the learned score added 104 separation flags on average.

\key{Length labels}Choosing the longer flight changes 11 of 150 judgments. With these labels, learned and constant returns were 433 and 410 at the tight width, and 161 and 132 at the wide width. Separate training and recalibration prevent attribution to individual judgments.

\clearpage
\section{Scope and limitations}
\key{Generalization to new flights}Splitting by pair lets a flight appear in both training and test data. On Escort, the discounted-sum model and the longer-flight rule predicted 95.3\% and 88.7\% of held-out choices, respectively. With 19 of 64 flights held out and all crossing pairs discarded, accuracy averaged 96.9\% and 93.1\%. Each of the five disjoint splits contained only 9--15 test pairs, and the methods differed by at most one correct prediction per split. Evidence for predictive value beyond duration is limited.

\key{Missing information}Patrol rewards visits to new cells and penalizes revisits. The position model cannot distinguish the two at identical locations. The gated learned policy covered 43\% of cells in 358 steps, compared with 41\% in 123 steps for engineered training. Its return was $-95$ versus $+58$. Coverage alone obscures the cost of revisiting cells.

\key{Uncertainty}The five training seeds share demonstrations and evaluation conditions. With independent matched differences and exchangeable signs, an exact two-sided sign-flip test has a minimum possible $p$ of $2/2^5=0.0625$. We chose the tolerance analyses, the shape-conflict subset and several controls after inspecting outcomes. The results concern one judge family, one simulator and one source policy per task.

\key{Conclusion}Explicit duration shifted judgments toward longer flights. The learned reward outperformed the constant under wide gates on Formation and Escort, but tightening the gate on the constant yielded higher returns on both tasks. Measuring shape, tracking and separation exposed failures that flight time alone concealed.

\appendix
\section{Evaluation and implementation details}\label{app:details}
\key{Task rewards}Let $H$ be the symmetric Hausdorff distance between centered positions and the fixed-orientation template $\{(0,0,0),(0,\pm2,0),(\pm\sqrt{3},\pm1,0)\}$ in metres. Let $D=\|\bar p-g\|_2$, $d_{\min}$ be minimum separation, and $\bar h$ the mean forward-axis component along world $x$. With $f=[1+(1.6H)^2]^{-1}$ and $s=\min(1,(d_{\min}/0.4)^2)$, each drone receives
\begin{align*}
 r_{\rm Formation}&=s\left[f(1+e^{-D}+\bar h)+0.4e^{-D}\right],\\
 r_{\rm Escort}&=s\left[f(1+e^{-D})+0.4e^{-D}\right].
\end{align*}
Both targets have altitude 1.5\,m. Escort uses a random initial phase and a fixed signed angular increment with magnitude uniform on $[0.009,0.030]$ radians per step. For Patrol, let $u,v,o$ count drones in new cells, in visited cells and outside the arena. Its reward is $(u-0.05v-0.2o)/7+0.1s$.

\key{Measurement}Each policy uses 30 evaluation seeds with 16 environments each. Return and length include the terminal transition. Automatic reset replaces the last pose, leaving at most 599 usable positions. We average window errors within each eligible flight before averaging over flights. Missing positions contribute zero to time within tolerance. The strict Formation metric smooths error with weight 0.8 on the previous value. An altitude flag requires a failed flight with minimum recorded altitude below 0.40\,m on the last row and no separation flag.

\key{Models}The reward network uses two attention layers on the complete graph with node features $(p_i-\bar p,p_i-g)$, mean pooling and a scalar output. The shared actor observes vehicle state, target displacement, relative drone positions and progress. It issues four rotor commands per drone. Escort observations omit target speed and direction. MAPPO uses a centralized critic, discount 0.99 and generalized advantage estimation with $\lambda=0.95$~\cite{schulman2016gae}. Failures cut the bootstrap. Time limits retain it~\cite{pardo2018time}.

\clearpage
\begingroup\small
\bibliographystyle{unsrtnat}
\bibliography{references}
\endgroup
\end{document}